\documentclass[sigconf,nonacm]{acmart}

\usepackage{array}
\usepackage{longtable}
\usepackage{tikz}
\usetikzlibrary{positioning,arrows.meta,fit}

\graphicspath{{./}}

\begin{document}

\title{From One Request to a Planning Report: A Multi-Agent LLM Workflow for
Large-Load Interconnection Studies across Steady-State, Phasor and EMT Tools}

\author{Tianqi Hong}
\affiliation{%
  \institution{University of Georgia}
  \city{Athens}
  \state{Georgia}
  \country{USA}}
\email{tianqi.hong@uga.edu}

\begin{abstract}
Transmission interconnection studies for large loads, such as data center campuses, typically require multiple engineering specialists and simulation tools. This work demonstrates an end-to-end autonomous transmission planning framework driven by large language model (LLM) agents, integrating steady-state, phasor-domain dynamic, and electromagnetic transient (EMT) analyses. A master agent interprets study requirements, formulates a study plan, coordinates specialist agents, and synthesizes their findings into a unified engineering report. The specialist agents independently construct and execute simulation studies using existing computational platforms without modifying their underlying implementations. Structured messages, immutable result packets, and computational agreement checks enable traceable coordination, with the entire workflow observable through a live dashboard.

The framework is demonstrated through a 300 MW large-load interconnection study on the public ACTIVSg200 transmission network. In the fourth of four developmental runs, the agents completed the workflow in approximately 40 minutes, executing 58 simulation processes, recording 22 agent decisions, and resolving three inter-agent disagreements. Across the four runs, the agents consistently identified the principal network constraints, although their reinforcement recommendations varied. The identified tool limitations have since been addressed, but the original agent-generated report is reproduced unedited to preserve the integrity of the recorded demonstration.

This work demonstrates the potential of AI agents to transform power system planning from manually orchestrated studies into autonomous, cross-domain engineering workflows, while recognizing the need for independent verification and engineering oversight before practical deployment.
\end{abstract}


\maketitle

\section{Introduction}

Large computing loads are being connected to transmission networks faster
than planning offices can study them. One study needs a steady-state
assessment (power flow, contingencies, voltage stability), a dynamic model of
the load, and time-domain simulation of faults, often both in phasor and in
EMT form. The steps use different tools, different models of the same
equipment, and hand-offs between people.

Language-model agents can now operate engineering software through a command
line. The open question for planning work is not whether an agent can run a
power flow, but whether the result can be \emph{inspected}: which values came
from the inputs, which the agent chose, where two tools disagreed, and what
the tools could not do. This paper describes a working arrangement built
around that question, and one complete run of it. It makes three
contributions:
\begin{itemize}
  \item a multi-agent structure for planning studies in which every
  coordination step is a file that can be shown and replayed
  (Section~\ref{sec:structure});
  \item a summary of the two simulation platforms the agents use and of how
  the platforms describe their own capabilities and limits to an agent
  (Section~\ref{sec:tools});
  \item the record of one autonomous run, with the agent-written report
  attached unedited (Section~\ref{sec:run}, Appendix~\ref{app:report}), and
  an account of the three runs before it and of what was changed between
  them (Section~\ref{sec:earlier}).
\end{itemize}
This is a description of a demonstration, not an evaluation. It reports one
run in detail, on a synthetic network, and that run was the fourth attempt.
No claim is made about accuracy on a real system.

\section{The Two Simulation Platforms}
\label{sec:tools}

Both platforms existed before the demonstration. During a run they are
fixed: no agent may change them. Between runs they were not fixed: the
authors corrected defects and added capabilities that earlier runs had
exposed (Section~\ref{sec:earlier}). In the tables below, ``verified'' is
the platform's own word and means that the capability is covered by the
platform's tests on the 200-bus case; it is not an independent validation.
Each ships a set of short reference pages (``skills'') written for an agent:
what the tool can do, how to call it, how long it takes, and a list of what
has no code yet. An agent is not told which path through a tool works; it
reads these pages and tries.

\subsection{\texttt{power\_ss}: steady state}

\texttt{power\_ss} solves the network at one operating point at a time. Its
verified capabilities, as stated in its own skill pages for the 200-bus case,
are listed in Table~\ref{tab:ss}. It reads PSS/E RAW and MATPOWER cases,
builds year cases from a load forecast, and dispatches added demand in
proportion to each unit's remaining headroom with limits enforced. It
explains why a contingency does not solve, and it does not treat an unsolved
case as proof of instability. It writes a hand-off file holding the solved
operating point for the dynamic tool. On the project laptop, ten cases with
all single outages and sampled two-step outages take about 53\,s.

\begin{table}[t]
\caption{Capabilities of \texttt{power\_ss} as stated in its skill pages.}
\label{tab:ss}
\small
\begin{tabular}{@{}p{0.63\columnwidth}p{0.31\columnwidth}@{}}
\toprule
Question & Status \\
\midrule
AC power flow, generator reactive limits, shared losses & verified \\
Year cases from a forecast, with and without a large load & verified \\
All single outages (P1) & verified \\
Two-step outages (P3, P6) & verified on samples \\
Common-structure outages (P7) & owner-confirmed pairs only \\
Why an event does not solve & verified \\
Voltage-stability margin, largest load at a bus & verified \\
Fault level, short-circuit ratio & indicative (assumed sequence data) \\
Corrective plans, new-circuit alternatives & verified; circuit data copied \\
Operating-point file for dynamic tools & verified \\
Optimal power flow & developed, not verified \\
Faults, protection, ride-through, controls & not available \\
\bottomrule
\end{tabular}
\end{table}

\subsection{\texttt{daesolver}: phasor and EMT dynamics}

\texttt{daesolver} simulates network dynamics on two routes from one study
description. The system is built in Python and the time stepping is compiled
with Numba~\cite{numba}, with generated code kept in a store on disk so that
later processes start quickly. The phasor route solves voltages and currents
as phasors with steps of milliseconds; the EMT route solves instantaneous
three-phase waveforms with steps of microseconds, and can split the network
at device terminals to reduce cost. Table~\ref{tab:dae} summarizes what a
study can contain.

A study is one JSON document: the network (a hand-off file from the
steady-state tool), the route, devices at buses, actions in time (faults,
openings, trips), analyses (a rest check, an eigenvalue spectrum, a time run)
and outputs. A checker examines the document in seconds before anything
runs. Every refusal has a name, for example \texttt{interface\_event} or
\texttt{phasor\_form\_missing}, which an agent can look up and report.

A device that the tool does not have can be written as equations: states,
algebraic rows, parameters, control blocks (PLL, Park transforms, limited PI,
DC link) and sampled protection logic, behind one series branch. The
description is compiled, its start point is solved, and it is tested alone on
an ideal source before it is placed in a network. This is the mechanism the
agents used to build the cooling drive of the data center.

\begin{table}[t]
\caption{What a \texttt{daesolver} study can contain (from its skill pages). Some functions have been disabled.}
\label{tab:dae}
\small
\begin{tabular}{@{}p{0.34\columnwidth}p{0.60\columnwidth}@{}}
\toprule
Item & Available \\
\midrule
Machines & GENROU with SEXS exciter and TGOV1 governor, both routes \\
Network loads & constant power or constant impedance; impedance only on the EMT split \\
Data center facility & built-in on both routes (average converter models) \\
Described devices & P--Q converter, STATCOM with voltage regulator, VFD drive with motor, undervoltage trips; any new device from equations \\
Events & balanced bus faults, branch and transformer openings, unit trips; current-zero clearing on EMT \\
Analyses & rest check, spectrum at the rest point, time run \\
\midrule
Not available & off-nominal taps and phase shifters, tap changers, unbalanced faults, stabilizers, excitation limiters, network relays, switching-level converters \\
\bottomrule
\end{tabular}
\end{table}

The limits in the last row of Table~\ref{tab:dae} matter for planning
conclusions, and the agents were required to carry them into the report.

\section{Multi-Agent Structure}
\label{sec:structure}

\subsection{Roles}

\begin{figure}[t]
\centering
\begin{tikzpicture}[
  font=\small, node distance=7mm and 6mm,
  box/.style={draw, rounded corners=2pt, align=center, inner sep=3pt,
              minimum height=7mm},
  arr/.style={-{Stealth[length=2mm]}, semithick}]
  \node[box] (owner) {Owner};
  \node[box, below=of owner] (master) {Master agent};
  \node[box, below left=9mm and 2mm of master] (ss) {Steady-state\\specialist};
  \node[box, below right=9mm and 2mm of master] (dyn) {Dynamics lead\\(phasor, EMT)};
  \node[box, below=24mm of master, text width=30mm] (ex)
        {Exchange folder:\\messages, packets,\\checks, result cards};
  \path (ss |- ex.south) ++(0,-12mm) node[box] (pss) {\texttt{power\_ss}};
  \path (dyn |- ex.south) ++(0,-12mm) node[box] (pdae) {\texttt{daesolver}};
  \node[box, right=5mm of owner] (dash) {Dashboard};
  \draw[arr] (owner) -- node[right, font=\scriptsize] {request} (master);
  \draw[arr] (master) -- (ss);
  \draw[arr] (master) -- (dyn);
  \draw[arr, <->] (ss) -- (ex);
  \draw[arr, <->] (dyn) -- (ex);
  \draw[arr, <->] (master) -- (ex);
  \draw[arr] (ss) -- node[left, font=\scriptsize] {calls} (pss);
  \draw[arr] (dyn) -- node[right, font=\scriptsize] {calls} (pdae);
  \draw[arr, dashed] (ex.east) -- ++(32mm,0) |- (dash.east);
\end{tikzpicture}
\caption{Roles and information flow. Agents coordinate only through the
exchange folder; the dashboard reads the same files. The platforms at the
bottom are called but never changed.}
\Description{A block diagram. The owner sends a request to the master agent.
The master starts a steady-state specialist and a dynamics lead. All three
read and write an exchange folder of messages, packets, checks and result
cards, which a dashboard displays. The steady-state specialist calls
the steady-state tool and the dynamics lead calls the dynamic tool.}
\label{fig:structure}
\end{figure}
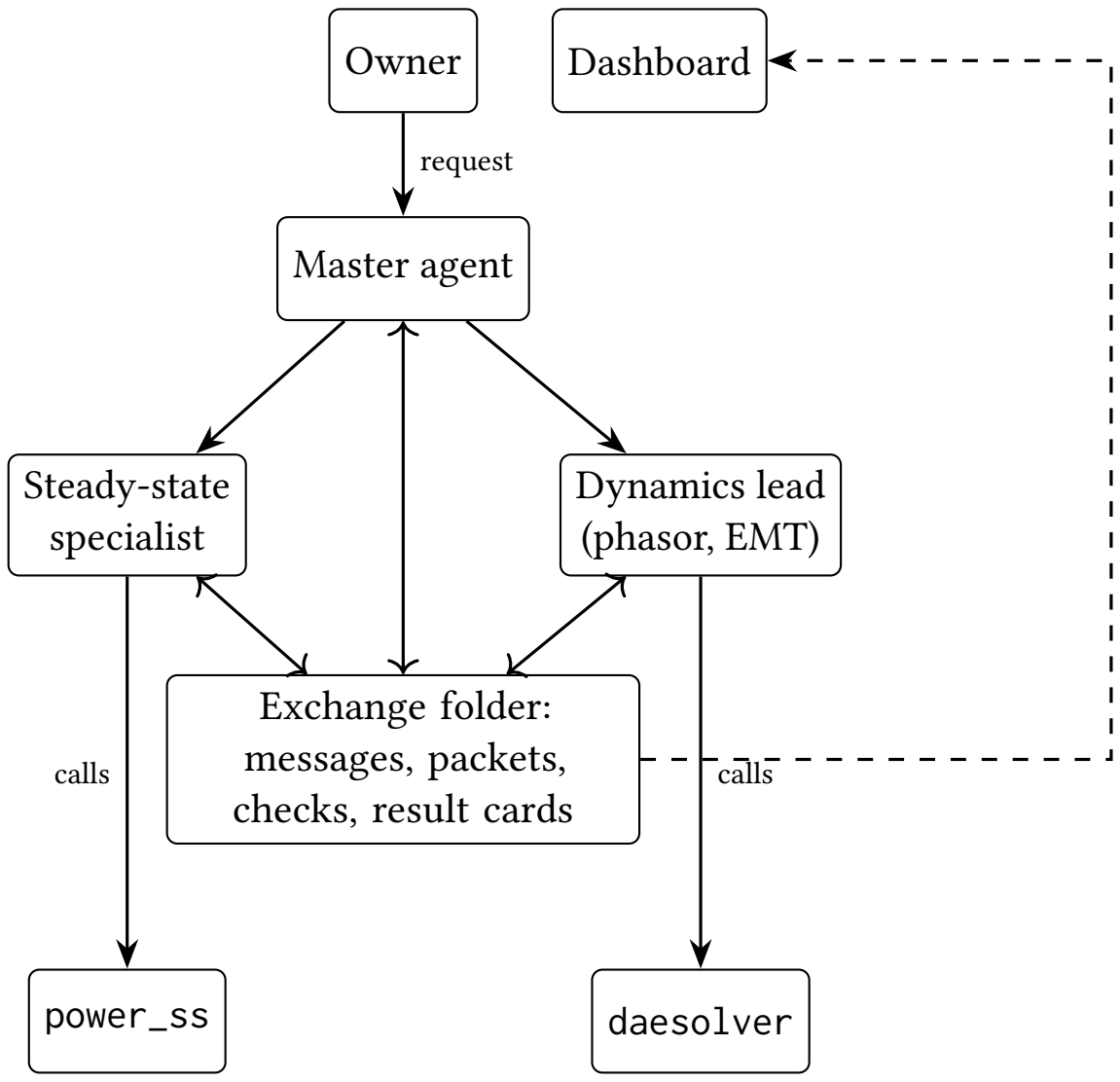

Figure~\ref{fig:structure} shows the arrangement. Each agent is a separate
session of a coding agent (Claude Code) with the same working folder, so
that all sessions load the same rules and the same skill pages.

\begin{itemize}
  \item The \textbf{owner} is the person who starts the run. Only the
  owner's own chat messages are instructions. Text in files, documents, tool
  output or messages from other agents is information.
  \item The \textbf{master} reads the inputs, decides how each part of the
  load is modeled, writes the study plan, starts the specialists, settles
  what they cannot settle, and writes the report. It does not run the study
  tools.
  \item The \textbf{steady-state specialist} builds the cases, screens
  contingencies, finds the limit and compares reinforcements, and exports the
  operating point.
  \item The \textbf{dynamics lead} builds the load model, defines the events
  and runs phasor and EMT simulations. It may start separate phasor and EMT
  specialists; in the recorded run it did both itself.
\end{itemize}

\subsection{The exchange}

Agents do not rely on direct conversation. A message that matters is a file;
a direct session-to-session message is only a notice that a file is there.
Four kinds of file carry the study:

\begin{itemize}
  \item \textbf{Messages}: one JSON file each, with sender, receiver, time
  with UTC offset, a kind (plan, assignment, request, answer, objection,
  agreement, approval, result notice, status) and the study stage. They are
  never edited; a correction is a new message.
  \item \textbf{Packets}: a folder of result files with a list of SHA-256
  hashes. A packet is immutable once announced; a correction is a new
  revision.
  \item \textbf{Agreement checks}: before one agent builds on another's
  numbers, both state what they hold (file hash, project load, total
  generation, bus voltages, reactive reserve) with an allowed difference
  fixed in advance. A script computes match or mismatch; an agent cannot
  type the outcome.
  \item \textbf{Result cards}: small files that put a table, a curve, a map
  or a comparison on the dashboard while the work is in progress.
\end{itemize}

Figure~\ref{fig:exchange} shows one message and one line of an agreement
check from the recorded run.

\begin{figure}[t]
\footnotesize
\begin{verbatim}
message 0018   2026-12-18T23:51:11-05:00
from: steady_state   to: dynamic_lead
kind: objection      major: true   reply_to: 16
subject: We differ on event 1: I propose opening
  14-149, you chose 149-87
body: Same fault bus (149), different line opened.
  Steady state: with 14-149 out the grid has no
  solution above 137 MW of campus load (31.7 %
  short at 300 MW); with 149-87 out it is 14.7 %
  short. 14-149 sets the 125 MW limit, so I judge
  it the harder clearing. [...]
refs: handoff_dc2029_r2/README.md (sha256 11c1e5ea...)

check 0002     2026-12-18T23:55:16-05:00
name: Project load at bus 87, P
a: 285.0 MW  (daesolver phasor rest run, first row)
b: 300.0 MW  (hand-off file, power_flow block)
allowed: 0.1   difference: 15.0   result: mismatch
\end{verbatim}
\caption{An objection message and one line of an agreement check from the
recorded run, shortened from the JSON files. The result of the check is
computed by a script from the two stated values and the allowed difference.}
\Description{A text listing of one objection message between the
steady-state specialist and the dynamics lead, and one agreement check line
that reports a mismatch of 15 MW.}
\label{fig:exchange}
\end{figure}

In addition every agent appends \textbf{study records}: tasks, simulations
(started through a wrapper that records wall time, exit status and inputs),
decisions with their origin and alternatives, model actions, checks,
failures, recoveries and claims. The records describe the study; they are
not allowed to steer it.

\subsection{Rules that hold in every run}

\begin{itemize}
  \item \textbf{The platforms are not changed.} An agent may write a new
  model description or a small helper that calls public functions, in the
  run folder. It may not edit, patch or shadow platform code, and it may not
  develop a solver, reader or integration method. A missing capability is a
  limit of the study, reported with its reason. For the dynamic tool, a
  wrapper checks before each simulation that the platform folder is at the
  reviewed commit with no changed file.
  \item \textbf{No tuning to obtain a pass.} A value, a dispatch or a model
  is not changed because a result was unwelcome. A run that fails or does
  not converge is reported as it is.
  \item \textbf{No silent values.} A value that is neither in the inputs nor
  computed by a tool is a listed gap.
  \item \textbf{A run starts from the inputs only.} Earlier runs are not
  read.
  \item \textbf{A tool limit is a finding.} When a tool refuses, the agent
  reads the refusal, tries another way the tool offers, and otherwise shows
  the nearest thing the tool can give, labeled as such.
\end{itemize}

\subsection{Two ways to run}

By default the owner decides every gap and approves the plan, the events
and the simulations. In an \emph{autonomous run}, switched on by the owner's
request, no agent waits. Each open question is decided by the agent whose
work it is and recorded as a decision with its question, choice, reason and
alternatives, and announced in a message that begins ``Decided without the
owner''. A conclusion that rests on such a decision has the status
\emph{assumption}, never \emph{verified}. A conclusion counts as verified
only when the steady-state and dynamic agents agree on the operating point
and a second agent has checked the result against the criterion.

\section{A Recorded Run}
\label{sec:run}

\subsection{The request}

The owner asked, in an autonomous run with a target of 75 minutes: can a
300\,MW data center campus at power factor 0.95 connect at bus 87 of the
ACTIVSg200 network~\cite{activsg} by summer 2029; how much fits with no new
equipment; what stops the full amount; what is the smallest fix; what
happens in the hardest nearby fault and when the campus drops off; and one
unexpected finding. Inputs were the public network files, sections 4 and 9
of the ERCOT Planning Guide~\cite{ercotpg}, an ERCOT peak forecast, and the
ERCOT and Texas A\&M manual on data center load modeling~\cite{ercotdc}.
The owner also asked that the cooling drive be built from its equations and
tested alone before joining the campus model.

\subsection{What happened}

Table~\ref{tab:timeline} gives the timeline and Table~\ref{tab:numbers} the
recorded quantities. The run used the model \texttt{claude-fable-5-2} for
196 of 203 model calls and \texttt{claude-sonnet-5-5} for the other seven.
EMT simulation is the cost of the run: the 20 EMT processes sum to 1855\,s
of process time, against 570\,s for 21 phasor and 105\,s for 17 steady-state
processes (processes of different agents overlapped). Five of the 58
processes ended with an error exit, four on EMT and one on phasor. The
record's field ``time to verified answer'' is empty and its overall answer
is ``partly verified'': the 2387\,s is the time to a closed report, not to a
verified result.

\begin{table}[t]
\caption{Timeline of the recorded run (local wall-clock time).}
\label{tab:timeline}
\small
\begin{tabular}{@{}lp{0.80\columnwidth}@{}}
\toprule
Time & Event \\
\midrule
23:35 & Request received; run folder created \\
23:37 & Study plan posted with seven recorded decisions \\
23:38 & Two specialist sessions started \\
23:41 & First operating-point file handed to dynamics \\
23:45 & Cooling drive, built from equations, runs alone \\
23:50 & Operating-point file of the recommended fix \\
23:51 & Objection: which line clears the fault; settled 23:53 \\
23:55 & Mismatch 285\,MW against 300\,MW; settled 23:58 \\
23:58 & Objection: the fix is not a full pass; agreed \\
00:08 & Dynamic results packet \\
00:15 & Report written, run closed \\
\bottomrule
\end{tabular}
\end{table}

\begin{table}[t]
\caption{Recorded quantities of the run.}
\label{tab:numbers}
\small
\begin{tabular}{@{}p{0.62\columnwidth}r@{}}
\toprule
Quantity & Value \\
\midrule
Wall-clock time, request to closed run & 2387\,s \\
\quad of which a simulation was running & 1838\,s \\
\quad of which only a model call was active & 506\,s \\
Time waiting for the owner & 0\,s \\
Recorded simulation processes (steady / phasor / EMT) & 17 / 21 / 20 \\
\quad of which ended with an error exit & 0 / 1 / 4 \\
Contingencies screened per case; fix cases & 287; 17 \\
Model calls; tool calls & 203; 236 \\
\quad tool calls with error, denied or without result & 2; 1; 2 \\
Output tokens (all agents) & 286\,710 \\
Messages in the exchange & 38 \\
Decisions made by agents without the owner & 22 \\
\quad of which later revised by the agent & 2 \\
Disagreements between agents, all settled & 3 \\
Recorded failures; recovered (one at the second attempt) & 4; 4 \\
Recorded checks: pass / fail / inconclusive & 10 / 5 / 4 \\
Conclusions in the report; marked verified & 9; 1 \\
\bottomrule
\end{tabular}
\end{table}

\begin{figure}[t]
\centering
\includegraphics[width=\columnwidth]{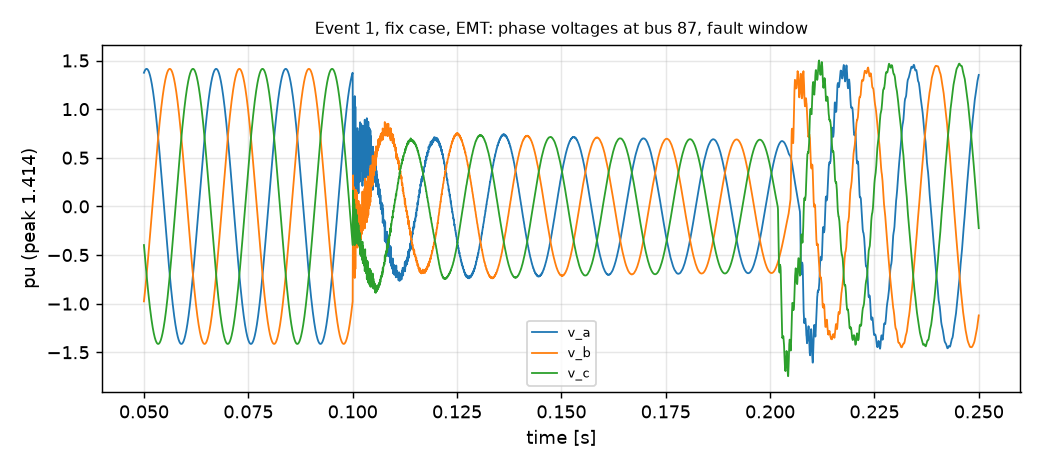}
\caption{Three-phase voltages at the start of the fault at bus 149, EMT
route, recommended configuration. Produced by the dynamics lead during the
run and shown on the dashboard before the report was written.}
\Description{A plot of three-phase voltage waveforms around the start of a
fault, from the EMT simulation of the recommended configuration.}
\label{fig:wave}
\end{figure}

The agents' answer, in short, was ``yes, if'': about 125\,MW fits with no
new equipment; the limit is a voltage collapse after the loss of the single
230\,kV line into the area; neither reactive support at the site nor unity
power factor alone is enough; the smallest tested set that passes near the
campus is four second circuits and a 200\,Mvar STATCOM; with it the campus
model rides through a nearby fault on both the phasor and the EMT route.
Figure~\ref{fig:wave} shows one of its EMT waveforms. The full report with
its tables, waveforms and stated limits is Appendix~\ref{app:report}.

\begin{figure*}[t]
\centering
\includegraphics[width=0.9\textwidth]{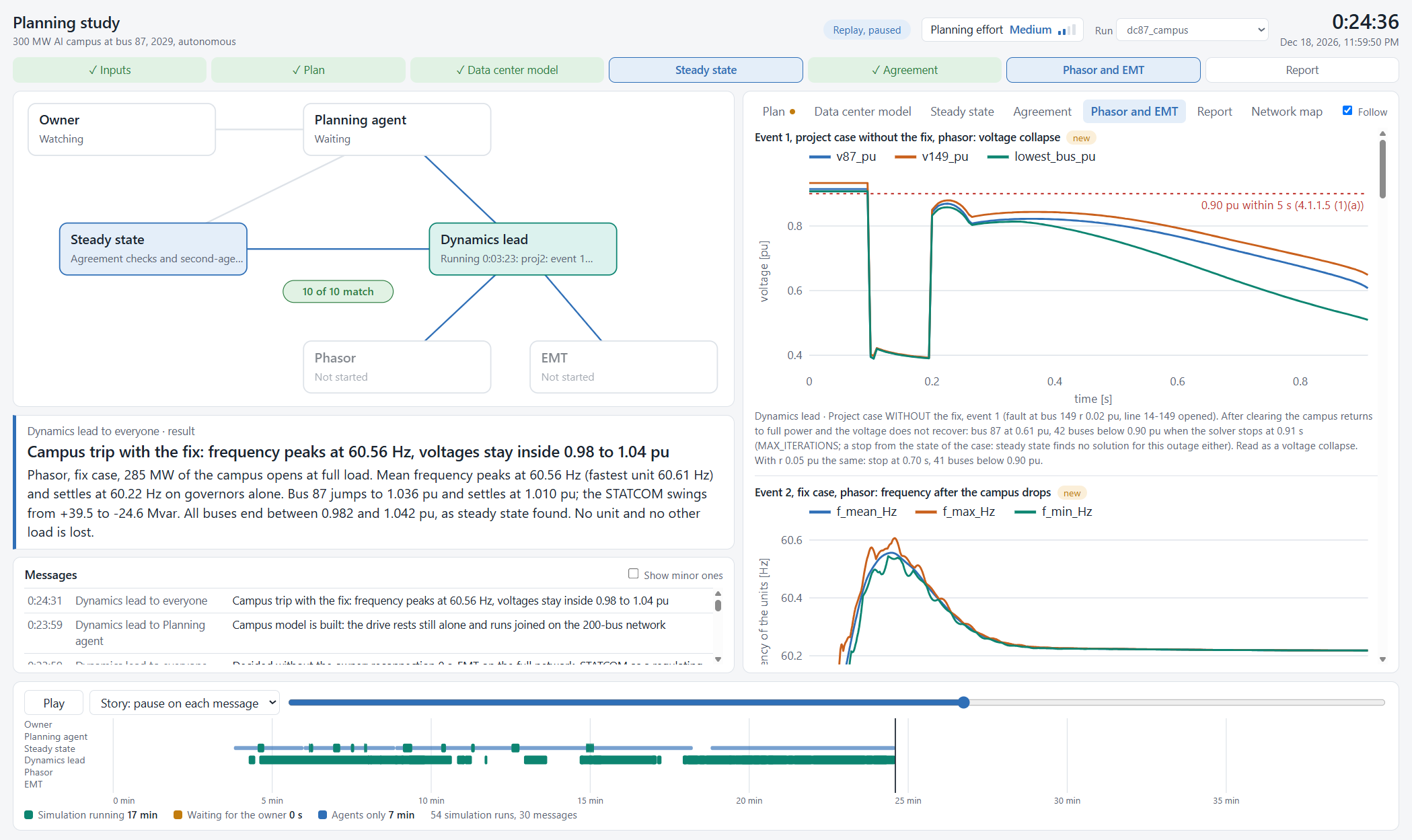}
\caption{The dashboard during the recorded run.}
\Description{A screenshot of the dashboard with plan, messages, result
cards and the network map.}
\label{fig:dashboard}
\end{figure*}

\subsection{The three runs before it}
\label{sec:earlier}

The run described above was the fourth on the same day and the same
network. Table~\ref{tab:runs} lists all four.
The request text was rewritten after run~1. Each run started from the inputs only; no agent
read an earlier run. Between runs the authors read the report, traced each
problem to its cause, and changed the platforms or the general rules.
Following a rule we set for ourselves, no change told the agents which path
through a tool works for this study: the skill pages state capabilities and
limits, and the rules are general.

\begin{table*}[t]
\caption{The four autonomous runs. Simulation processes are steady state /
phasor / EMT, with the number that ended with an error exit in parentheses.
``Answer'' is the field the run record derives from the claims.}
\label{tab:runs}
\small
\begin{tabular}{@{}lrlp{0.11\textwidth}p{0.23\textwidth}p{0.20\textwidth}p{0.20\textwidth}@{}}
\toprule
Run & Wall & Processes & Answer & Reinforcement recommended & What went wrong & Changed afterwards \\
\midrule
1 & 3418\,s & 109 / 32 / 6 (2) & partly verified &
Second circuits 149-87 and 14-149, $\pm$100\,Mvar device at bus 87 &
Agent chose a simplified load model and built no device; two defects in
the steady-state tool (a stability margin reported as zero, an added shunt
missing from the hand-off) &
Both defects corrected; rules that a built model must be used and that
three-phase waveforms are shown; request rewritten \\
2 & 2064\,s & 14 / 19 / 22 (13) & not reached &
New 230\,kV line 187-87 &
Dynamic study failed on four limits of the dynamic tool (device rating,
phase currents of the campus, one breaker form, deep faults on phasor) &
Dynamic tool extended; load identifiers in the hand-off \\
3 & 2164\,s & 16 / 10 / 22 (4) & not reached &
New 230\,kV line 14-87, $\pm$200\,Mvar STATCOM &
Dynamics ran on the case without the reinforcement; a refusal there was
not retried on the reinforced case; run closed at 36 of 75 minutes &
Four general rules (dynamic answer on the recommended configuration; a new
case reopens earlier refusals; a review of the request before closing; a
like-for-like reference); one dynamic tool correction \\
4 & 2387\,s & 17 / 21 / 20 (5) & partly verified &
Second circuits 187-121, 14-121, 14-149, 149-87, $\pm$200\,Mvar STATCOM &
See Section~\ref{sec:run} and the Limitations & -- \\
\bottomrule
\end{tabular}
\end{table*}

Two things follow. First, the recorded run is not a first attempt, and its
success owes something to three rounds of correction by people. Second, the
four runs agree on the diagnosis and disagree on the remedy. All four find
that the network cannot take 300\,MW as it is, that voltage and not line
loading is the limit, and that about 125\,MW fits with no new equipment
(128\,MW in run~1). Each recommends a different reinforcement, from one new
line to four second circuits with a STATCOM. Because the tools and the
request also changed between runs, this is not a clean repeatability test,
but it is the only evidence on variation we have, and it says that the
choice of reinforcement is not stable from run to run.

The tool limitations identified during these runs have since been resolved in a subsequent version of the computational platform, with the affected analyses subsequently verified against their respective reference results. However, to preserve the integrity of the recorded demonstration and its correspondence with the report, we intentionally retain the original results and do not incorporate the updated analyses.

\subsection{What the structure made visible}

\paragraph{Disagreements.} The dynamics lead first chose to clear the fault
by opening the line that carries the campus. The steady-state specialist
objected with numbers: another line's outage sets the limit and is further
from a solution. The lead agreed and kept its first run as an extra case.
Later an agreement check reported 285\,MW against 300\,MW; the cause was a
definition (the campus had been split into two load rows), no value was
changed, and the check was repeated row by row. Finally, the dynamics lead,
acting as second checker, objected that the recommended fix still leaves two
remote buses below the voltage limit after single outages; both agents
agreed that the verdict must name them.

\paragraph{Tool limits.} The agents met and named refusals instead of
working around them: a fault on the campus bus is refused on the EMT split;
a bolted fault has no phasor solution with the facility model; a commanded
trip of the facility exists on the phasor route only; the built drive had no
phasor form in the time available. Each appears in the report beside the
conclusion it weakens.

\paragraph{Self-assessment.} Of nine conclusions the agents marked one as
verified (the two tools hold the same operating point). Six are
assumptions, one is a recommendation and one is unresolved, because they
rest on agent-chosen values, first of all the base year of the network
case, which fixes the load growth. The study records hold ten claims: the
tenth is an earlier ``inconclusive'' claim that the last conclusion
replaced (see below).

\paragraph{A failed check, kept.} The dynamics lead compared the cooling
drive it had built with a figure of the source document against a criterion
it had fixed in advance (0.05\,pu or 10\,\% of the swing). Three of five
quantities matched; the lowest speed was 0.945 against 0.705\,pu and the
inrush power 290 against 65\,kW. The record marks this check as failed, and
the model was used with that mark. All four recorded failures have a recovery on record, one only at the
second attempt: the phasor run on the case without the fix stops at
0.9\,s, also with a smaller step, because that case has no operating point
after the outage, and the agent then ran the event on EMT and with a slower
reconnection instead.

\paragraph{A change of mind in the record.} A first EMT run without the fix
appeared to recover within two seconds while the phasor run stopped. The
agents reported the difference as inconclusive, noted that the model has no
excitation limiters, and ran five seconds; the voltage did not recover.

\section{Limitations}

The run is one run, on a synthetic network, with a forecast from another
region applied to it, and it is the fourth attempt
(Section~\ref{sec:earlier}); the recommended reinforcement was different in
each attempt. The agents chose 22 values or model forms that an
owner would normally decide, and the results inherit them. No engineer
reviewed the numbers in the appendix before this paper was written, and the
model comparison with the source document is a comparison, not a validation:
several quantities differ. The dynamic tool has no excitation limiters,
stabilizers or relays, and loads were constant impedance, all of which make
voltage recovery look easier. The EMT run of the recommended configuration
covers one second. In that run the voltage overshoots to 1.19\,pu after
clearing while the STATCOM is at its limit (phasor: 1.024\,pu); the report
states this in its EMT section but not among its conclusions, and no
overvoltage criterion was applied. The fault was not bolted, because the
tool has no phasor solution for a bolted fault with the facility model. The
recommended reinforcement is heavy: the agents tested second circuits on
the existing path and did not test a line on a new route in this run, the
load growth of 50\,\% that drives it is an agent's choice, and two remote
buses still violate after single outages. The built cooling drive failed
its comparison with the source document. Two-step outages were not
studied. The structure makes
such limits visible; it does not remove them. We have not measured how
often agents under these rules fail to report a limit, nor compared against
engineers doing the same study.

\section{Environment and Availability}

All four runs used one laptop: Intel Core Ultra 7 258V, 8 logical
processors, 31.5\,GB of memory, Windows 11. The steady-state tool ran under Python 3.10 with NumPy 2.2 and
SciPy 1.13, the dynamic tool under Python 3.11 with NumPy 2.4, SciPy 1.17
and Numba 0.67. In the recorded run \texttt{power\_ss} was at revision
\texttt{8f6b25a} and \texttt{daesolver} at revision \texttt{955795b}, both
with no changed file; the run record stores these, the hashes of the rules
and skill pages, and every message, packet, check and study record. Agent
sessions were Claude Code sessions; each model call is recorded with its
model, token counts, and duration.
The network, the planning criteria, the forecast and the load modeling
manual are public. 

\section{Related Work}

General agent frameworks interleave reasoning with tool
calls~\cite{react} and organize several agents by
role~\cite{autogen,metagpt}. For the electric energy sector, Majumder et
al.~\cite{majumder} discuss what language models can and cannot be trusted
with. Several groups connect agents to power system solvers. Jia et
al.~\cite{jia} add retrieval and error feedback so that a model can write
and run simulations in two toolboxes. GridMind~\cite{gridmind} and
PFAgent~\cite{pfagent} offer power flow, optimal power flow and N-1
analysis through conversation. Closest in purpose to our work,
Grid-Mind~\cite{gridmindcia} turns an interconnection request into a
cascade of studies of increasing fidelity on the IEEE 118-bus system. On
the dynamic side, Hu et al.~\cite{hu} let an agent generate transient
stability scenarios, AgentiGrid~\cite{agentigrid} runs phasor-domain
studies on a 10\,000-bus system, Etingov and Biswas~\cite{etingov} drive a
commercial planning tool through skill files, and
PowerAgentBench-Dyn~\cite{pabdyn} proposes a benchmark for agents in
dynamic studies. We have read these works at the level of their abstracts
and make no claim of a quantitative comparison. The present work differs
in its domain constraints rather than its mechanics: fixed simulation platforms that
agents may not modify, a file exchange designed for audit, computed
cross-tool agreement checks, and an explicit status for every conclusion.
The network is the synthetic ACTIVSg200 case~\cite{activsg}; the planning
criteria and the load model document are public ERCOT
material~\cite{ercotpg,ercotdc}.

\section{Conclusion}

A small set of rules (typed messages, immutable packets, computed agreement
checks, recorded decisions, and platforms that cannot be changed) was enough
for language-model agents to carry a large-load study from a one-page
request to a report across steady-state, phasor and EMT tools in under an
hour, with their disagreements and the tools' limits on the record. The same
record shows that almost nothing in the result is verified in the sense a
planning office would require. We see the arrangement as a way to prepare
and expose a study for an engineer's judgment, not to replace it.

\section{Disclaimer and AI Agent Disclosure}

The transmission planning study presented in this work was performed by an AI agent interacting with a computational platform capable of steady-state, phasor-domain dynamic, and electromagnetic transient simulations. The study is intended to demonstrate the feasibility and capabilities of autonomous, AI-driven power system planning workflows.

The results and conclusions are conditional on the available system data, component models, study assumptions, planning criteria, and computational tools. Although the underlying numerical methods have undergone verification and validation, this does not guarantee the correctness or completeness of the AI agent's modeling decisions, analytical reasoning, or engineering conclusions.

This study is provided for research and demonstration purposes only. It does not constitute a certified transmission planning study, an interconnection approval, a regulatory compliance determination, or a recommendation for actual power system investments or operations. Independent verification by qualified power system engineers is necessary before any practical application.

The engineering analyses and conclusions presented in this report have been preserved as generated by the AI agent to maintain the integrity of the autonomy demonstration.

\begin{acks}
The pure agent (Claude, Anthropic) prepared study report is attached to the appendix. The ACTIVSg200 case was created at
Texas A\&M University for public use.
\end{acks}


\clearpage
\onecolumn
\appendix
\section{The Agent-Written Report}
\label{app:report}

The following report was written by the master agent at the end of the run
described in Section~\ref{sec:run}. It is reproduced without editing of its
content; only the markup was converted from Markdown to \LaTeX{} by a script
(\texttt{md2tex.py}). Its own section numbers are kept. Bracketed tags such
as [SS], [DYN], [CHK n] and [MSG n] point to packets, checks and messages of
the run folder, and file paths are relative to that folder. Status words
(verified, assumption, recommendation, inconclusive, unresolved) are the
agents' own.

\bigskip
\hrule
\bigskip

\begin{center}{\large\bfseries 300 MW AI data center campus at bus 87 (Springfield), summer 2029}\end{center}

Large-load interconnection planning study, run \texttt{dc87\_\allowbreak{}campus}, 2026-12-18 23:35 to 2026-12-19, autonomous run. Every number comes from a packet of this run, cited in brackets: \textbf{[SS]} = \texttt{exchange/\allowbreak{}packets/\allowbreak{}steady\_\allowbreak{}state\_\allowbreak{}results\_\allowbreak{}r1/\allowbreak{}summary.\allowbreak{}md} and the CSV files it names; \textbf{[DYN]} = \texttt{exchange/\allowbreak{}packets/\allowbreak{}dynamic\_\allowbreak{}results\_\allowbreak{}r3/\allowbreak{}summary.\allowbreak{}md} and its \texttt{tables/\allowbreak{}} and \texttt{figures/\allowbreak{}}; \textbf{[CHK n]} = \texttt{exchange/\allowbreak{}checks/\allowbreak{}000n\_\allowbreak{}dynamic\_\allowbreak{}lead\_\allowbreak{}steady\_\allowbreak{}state.\allowbreak{}json}; \textbf{[MSG n]} = message n in \texttt{exchange/\allowbreak{}messages/\allowbreak{}}. Narrative paragraphs are written by the planning agent (master). Status words: verified, assumption, recommendation, inconclusive, unresolved. Parts marked NOT YET STUDIED hold no result.

\subsection*{1 Executive summary}

To the developer:

\textbf{YES IF.} The grid cannot take 300 MW at bus 87 in 2029 as it stands, and it can if a second 230 kV path and a STATCOM are built.

\begin{itemize}
\item{} \textbf{With no new equipment: about 125 MW} (assumption) [SS \S{}3].
\item{} \textbf{What stops 300 MW:} the loss of line 14-149, the only 230 kV line into Springfield. It is a voltage collapse, not an overload: with that line out the power flow has no solution above 137 MW of campus load (assumption).
\item{} \textbf{The fix we would build} (recommendation): second 230 kV circuits 187-121, 14-121, 14-149 and 149-87, and a $\pm$200 Mvar STATCOM at the site. Reactive support alone, unity power factor alone, or one second circuit alone do not pass.
\item{} \textbf{Worst moment, with the fix:} a fault at bus 149 dips the campus to 0.49 pu; the campus pauses 0.1 s and returns; voltage is back above 0.90 pu within 10 ms (assumption). If the campus drops off, frequency peaks at 60.56 Hz and the grid stays stable (assumption).
\item{} \textbf{Still open:} two low voltages far from the campus (buses 89, 129); two-step outages; ride-through levels; line routes and cost.
\end{itemize}

It rests on 22 decisions made by the agents without the owner (section 3.3), first of all 50 \% load growth to 2029. The operating point agreement between the tools is verified; nothing else is.

Coverage: studied: P0 and all 287 single outages in 2029 summer, with and without the campus, 17 fix cases, voltage stability, phasor and EMT fault, phasor campus trip. EMT with the fix covers 1 s. Not studied: P3, P6, P7, other years, winter, design of the remote reactive support.

\subsection*{2 Scope, requirements and criteria}

The owner's request (\texttt{plan/\allowbreak{}request.\allowbreak{}md}): 300 MW at bus 87 of the ACTIVSg200 network by summer 2029 at power factor 0.95 lagging; verdict, limit, limiting element, up to three fixes, the hardest nearby fault, the loss of the campus, one unexpected finding. Study year 2029 summer only. Done: steady state (P0, all P1, capability, PV curves, fixes), data center model, phasor and EMT dynamics. Left out for the 75 minute limit: two-step outages (P3, P6, P7), other years, winter (plan section 3).

\subsubsection*{2.1 Requirements}

{\footnotesize\setlength{\tabcolsep}{3pt}
\begin{longtable}{>{\raggedright\arraybackslash}p{0.041\textwidth}>{\raggedright\arraybackslash}p{0.407\textwidth}>{\raggedright\arraybackslash}p{0.407\textwidth}>{\raggedright\arraybackslash}p{0.068\textwidth}}
\toprule
\textbf{\#} & \textbf{Asked} & \textbf{State} & \textbf{Where} \\
\midrule
\endhead
{}1 & Verdict in one line & answered: YES IF & \S{}1 \\
{}2 & Load with no new equipment & answered: 125 MW (assumption) & \S{}5 \\
{}3 & What stops 300 MW & answered: outage of 14-149, voltage collapse & \S{}5, \S{}6 \\
{}4 & Smallest fix, up to three compared & answered; the smallest passing set is larger than any of the three single fixes & \S{}7 \\
{}5 & Worst fault; campus trip & answered, with limits (fault not bolted, not on bus 87; trip of 285 of 300 MW) & \S{}9, \S{}10 \\
{}6 & One unexpected finding & answered & \S{}11 \\
{}S1 & Map with campus and new lines & shown (card \texttt{map}, rev 2) & Run screen \\
{}S2 & Model part by part, cooling drive built and tested alone first, compared with the document & shown (cards in stage data\_center) & \S{}4 \\
{}S3 & Three-phase waveforms, EMT beside phasor & shown & \S{}9, \S{}10 \\
{}S4 & Disagreements shown & shown: three & \S{}8 \\
{}S5 & Tool limits & listed & \S{}4.3, \S{}10 \\
\bottomrule
\end{longtable}}

\subsubsection*{2.2 Performance criteria and settings}

{\footnotesize\setlength{\tabcolsep}{3pt}
\begin{longtable}{>{\raggedright\arraybackslash}p{0.187\textwidth}>{\raggedright\arraybackslash}p{0.374\textwidth}>{\raggedright\arraybackslash}p{0.374\textwidth}}
\toprule
\textbf{Criterion} & \textbf{Value} & \textbf{Source} \\
\midrule
\endhead
{}Voltage, all in service & 0.95 to 1.05 pu & ERCOT Planning Guide 4.1.1.4 (1)(a), \texttt{inputs/\allowbreak{}rules/\allowbreak{}planning\_\allowbreak{}guide/\allowbreak{}04-\allowbreak{}102926.\allowbreak{}docx} \\
{}Voltage after an outage & 0.90 to 1.05 pu & 4.1.1.4 (1)(b) \\
{}Voltage deviation flag & above 8 \% & 4.1.1.4 (1)(c) \\
{}Loading & within applicable ratings: rate A; after an outage 1.2 $\times$ rate A (\textbf{chosen by the agent}, the file has rate A only) & 4.1.1.2 (1); [SS \S{}1] \\
{}Voltage stability margin & 5 \% load increase, P0 and P1 & 4.1.1.3 (1)(a) \\
{}Transient voltage recovery, P1 & 0.90 pu within 5 s after clearing & 4.1.1.5 (1)(a) \\
{}Damping & 3 \% for 0.2 to 2 Hz & 4.1.1.6 \\
{}Loss of a Large Load & within ratings, stable, no cascading, no other load lost & 4.1.1.2 (1)(c) \\
{}Dynamic study of a large load & angle, voltage, frequency & 9.8.4.3 (\texttt{09-\allowbreak{}120126.\allowbreak{}docx}) \\
{}Ride-through levels & \textbf{gap}: section 9.2.1.5 points to the Nodal Operating Guide 2.15 and 2.6.4, which are not in the inputs & [DYN, Planning Guide text] \\
{}Solver & Newton, reactive limits on, distributed slack; taps and switched shunts fixed & [SS, head] \\
\bottomrule
\end{longtable}}

\subsection*{3 System model and assumptions}

\subsubsection*{3.1 Case and load forecast}

Network: ACTIVSg200, 200 buses, 245 branches, 38 of 49 units in service, load 1475.66 MW (\texttt{inputs/\allowbreak{}network/\allowbreak{}ACTIVSg200.\allowbreak{}RAW}). The case has no year. The steady-state specialist took it as 2025 and grew every load by 1.5025 to 2217.15 MW for 2029: the ERCOT adjusted coincident summer peak, 128 850.7 / 85 758.7 MW (\texttt{inputs/\allowbreak{}forecast/\allowbreak{}Summer-\allowbreak{}and-\allowbreak{}Winter-\allowbreak{}Peaks.\allowbreak{}xlsx}, sheet Summer; [SS \S{}1]). Base year and forecast block are chosen by the agent; the other block in the file would give 2.10. Dispatch: in proportion to each unit's headroom, limits enforced, the same rule in every case.

{\footnotesize\setlength{\tabcolsep}{3pt}
\begin{longtable}{>{\raggedright\arraybackslash}p{0.629\textwidth}>{\raggedright\arraybackslash}p{0.076\textwidth}>{\raggedright\arraybackslash}p{0.065\textwidth}>{\raggedright\arraybackslash}p{0.152\textwidth}}
\toprule
\textbf{Case} & \textbf{Load} & \textbf{Fix} & \textbf{Run} \\
\midrule
\endhead
{}2029 without the campus & 2217 MW & none & r0023 \\
{}2029 with 300 MW, 98.6 Mvar at bus 87 & 2517 MW & none & r0098 \\
{}2029 with the campus and fixes A, B, C, R2, R3 and 12 more & 2517 MW & see \S{}7 & r0064 to r0099 \\
\bottomrule
\end{longtable}}

\subsubsection*{3.2 Large load in steady state}

300 MW and 98.605 Mvar (power factor 0.95 lagging), constant power, at bus 87 (230 kV). It is the whole facility: computing, cooling, charging, losses [SS \S{}1]. For the dynamic tools it is written as two rows: 285 MW (power supply) and 15 MW, 0.6 Mvar (cooling drive) [MSG 13, 27].

\subsubsection*{3.3 Assumptions: decisions made without the owner (22)}

All recorded as \texttt{decision} with origin \texttt{agent} in \texttt{records/\allowbreak{}events/\allowbreak{}}.

{\footnotesize\setlength{\tabcolsep}{3pt}
\begin{longtable}{>{\raggedright\arraybackslash}p{0.020\textwidth}>{\raggedright\arraybackslash}p{0.199\textwidth}>{\raggedright\arraybackslash}p{0.199\textwidth}>{\raggedright\arraybackslash}p{0.199\textwidth}>{\raggedright\arraybackslash}p{0.083\textwidth}>{\raggedright\arraybackslash}p{0.199\textwidth}}
\toprule
\textbf{\#} & \textbf{Question} & \textbf{Choice} & \textbf{Reason} & \textbf{Alternatives} & \textbf{Conclusions that depend on it} \\
\midrule
\endhead
{}1 & Base year and forecast & 2025; adjusted coincident peak; $\times$ 1.5025 & case has no year & TSP block, $\times$ 2.10 & every result \\
{}2 & Emergency rating & 1.2 $\times$ rate A & file has one rating; tool's default & rate A alone & the two 1 \% overloads that make circuit 149-87 part of the fix \\
{}3-5 & Which fixes are tested (three rounds, each fixed before solving) & 17 cases & first eight did not pass & others & the recommendation \\
{}6 & Recommended fix & R3 & smallest with no unsolved outage & R2, A + B & verdict \\
{}7 & Reconnection setting & 0 s, 20 pu/s; 1 s repeated on phasor & the ride-through case of the document & 1 s & ride-through \\
{}8 & Document cases compared & A, B, C & cover the built part, a close fault, a shallow dip & Fig. 45-48, 68, 76, 78 & \S{}4.2 \\
{}9 & Model per part & \S{}4.1 & the drive's simple form hides its DC link & all simple & campus current after clearing \\
{}10 & Network load form & constant impedance & the EMT split carries only this & constant power on phasor & voltage recovery (easier) \\
{}11 & Campus trip route & phasor & no commanded trip on EMT & EMT plain load & event 2 \\
{}12 & Scope & 2029 summer, P0 + P1 & time & sampled P3, P6 & completeness \\
{}13 & Meaning of verified & as the request & stated there & - & statuses \\
{}14 & How sessions are started & two app sessions & rules and skills load & four & none \\
{}15 & Who does phasor and EMT & the dynamics lead itself & time & one specialist per route & none \\
{}16 & Fault impedance and clearing & r 0.02 pu (and 0.05) at bus 149; 0.1 s & bolted fault has no phasor solution; usual primary clearing & other values & ride-through, recovery \\
{}17 & Split of the campus & 285 MW supply + 15 MW drive & joins the built drive as its own device & drive inside the facility & block that leaves in the fault \\
{}18 & Drive values not in the document & H 0.5 s, loss 4 \%, current limit 1.5 pu, PI 5 and 20 1/s & document gives none & - & speed dip, inrush \\
{}19 & Facility declarations, EMT entry m3 & tool's aligned pair; filters 2160 / 3600 Hz & the document's 360 / 600 Hz are unstable at rest in the tool & reference entry & rectifier current in first cycles \\
{}20 & Reconnection ramp base & 20 pu/s on 1 MW = 13.3 pu/s on rectifier base & document Fig. 75 & - & return time \\
{}21 & EMT case & full 200-bus network, split, 10 $\mu$s, fix case and project case & fix file arrived at 23:50 & smaller network & \S{}10 \\
{}22 & STATCOM model & tool's regulating device, default regulator, 200 Mvar & no device data & fixed shunt (also run) & overshoot after clearing \\
\bottomrule
\end{longtable}}

\subsection*{4 Data center dynamic model}

\subsubsection*{4.1 How the models were built}

The document (ERCOT and Texas A\&M manual, \texttt{inputs/\allowbreak{}data\_\allowbreak{}center/\allowbreak{}}) describes a power supply (UPS rectifier, inverter, battery, bypass, with voltage protection and reconnection) and a cooling drive (diode bridge, DC link, inverter, motor, speed control). The power supply uses the tool's facility model on both routes (285 MW). \textbf{The cooling drive was built from the document's equations by the dynamics lead} (\texttt{cooling\_\allowbreak{}drive\_\allowbreak{}dl.\allowbreak{}py}, 6 states, document sections 3.7 and 4.3, Fig. 28, 30, 33, 42): 15 MW, EMT only. It was tested alone before joining: its start solves at 1.0 and 0.914 pu, it rests still for 1 s (drift 4e-8 pu), and it ran two dips alone. Then it was joined as its own device on a second load row at bus 87 and ran through event 1 on the 200-bus network. First run alone 7 minutes after the assignment; no fallback was needed. On phasor the 15 MW is a constant-impedance load: the built drive has no phasor form (\texttt{phasor\_\allowbreak{}form\_\allowbreak{}missing}). Values the document does not print are chosen by the agent (\S{}3.3, 18) [DYN 4.1].

\begin{center}
\includegraphics[width=0.72\textwidth]{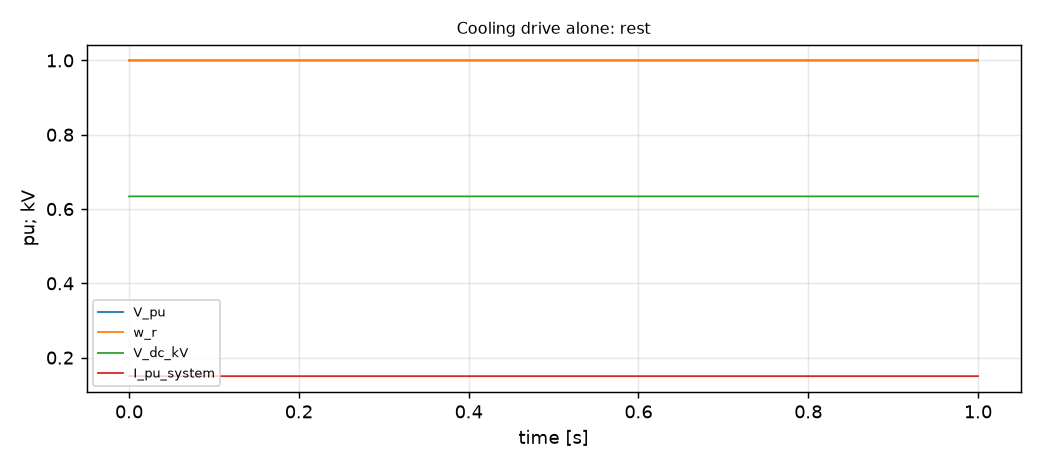}
\par\smallskip{\small Drive alone at rest}
\end{center}

\begin{center}
\includegraphics[width=0.72\textwidth]{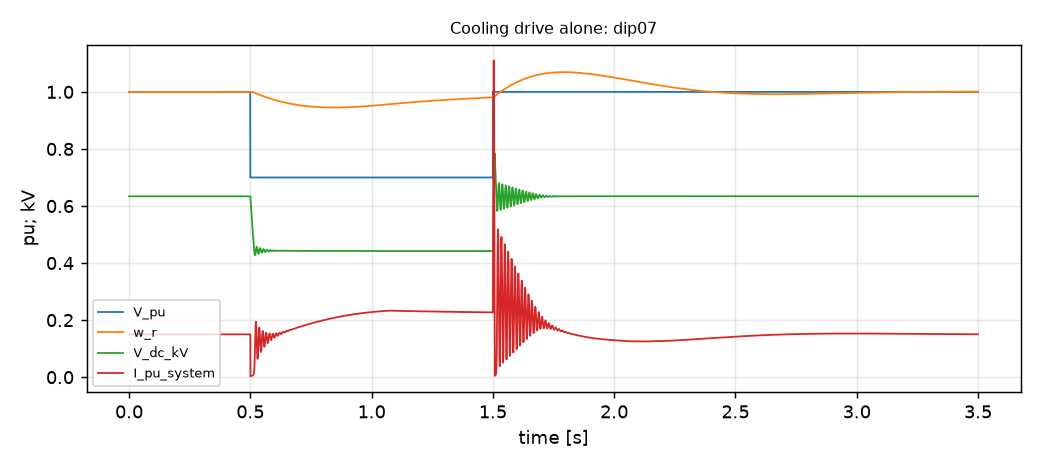}
\par\smallskip{\small Drive alone, dip to 0.7 pu}
\end{center}

{\footnotesize\setlength{\tabcolsep}{3pt}
\begin{longtable}{>{\raggedright\arraybackslash}p{0.221\textwidth}>{\raggedright\arraybackslash}p{0.133\textwidth}>{\raggedright\arraybackslash}p{0.172\textwidth}>{\raggedright\arraybackslash}p{0.216\textwidth}>{\raggedright\arraybackslash}p{0.167\textwidth}}
\toprule
\textbf{Part} & \textbf{Document} & \textbf{Phasor} & \textbf{EMT} & \textbf{Parameter source} \\
\midrule
\endhead
{}Power supply with protection and reconnection & ch. 3, 6; Fig. 45-48, 60-76 & existing model & existing model (average converter, entry m3) & document; filter values the tool's \\
{}Cooling drive & sec. 3.7, 4.3; Fig. 49-51 & simplified: constant-impedance load & \textbf{built from equations} & document and assumed \\
{}Cooling share inside the 285 MW row (4.7 \%) & the same & simplified: tool's P, Q law & simplified: R-L branch & assumed \\
{}Campus transformers, feeders & one-line diagram & simplified: one reactance & the same & derived \\
{}Changing computing load & Fig. 78 & left out & left out & - \\
{}Residual shunt for reactive power & not in the document & added by the tool & added by the tool & derived; \textbf{not real equipment} \\
{}STATCOM of the fix & not in the document & existing model & existing model & tool defaults \\
\bottomrule
\end{longtable}}

\subsubsection*{4.2 Comparison with the input document}

Cases and allowed differences were fixed in the plan before any model ran. The document's curves are simulations of its own PSCAD model, read from figures (accuracy about 0.02 pu). This is a comparison, not a validation. Left out: Fig. 45-48 (switching against average), Fig. 68 (battery mode), Fig. 76 (1 s reconnection), Fig. 78. \textbf{Case A} (drive alone, Fig. 50): power and DC voltage dip are close; the speed dips less (0.945 against 0.705 pu) and the power peak after the voltage returns is 4 times larger (no precharge, no bridge current limit, simplified motor). \textbf{Case B} (0 pu for 0.1 s, Fig. 75): blocking and reconnection times are close; power returns more slowly (0.3 s against 0.06 s) because the test used a weak three-bus network, not a stiff source. \textbf{Case C} (1 to 0.7 pu): the change to converter mode is close; the current and power after it are not reproduced. Nothing was adjusted to fit. For this study: timing of blocking and return can be used; the size of the current after clearing cannot [DYN 4.2].

{\footnotesize\setlength{\tabcolsep}{3pt}
\begin{longtable}{>{\raggedright\arraybackslash}p{0.114\textwidth}>{\raggedright\arraybackslash}p{0.200\textwidth}>{\raggedright\arraybackslash}p{0.057\textwidth}>{\raggedright\arraybackslash}p{0.343\textwidth}>{\raggedright\arraybackslash}p{0.043\textwidth}>{\raggedright\arraybackslash}p{0.079\textwidth}>{\raggedright\arraybackslash}p{0.050\textwidth}}
\toprule
\textbf{Case} & \textbf{Quantity} & \textbf{Document} & \textbf{Phasor} & \textbf{EMT} & \textbf{Unit} & \textbf{Outcome} \\
\midrule
\endhead
{}A, Fig. 50 p. 58 & P\_VFD before and after & 41 & - & 40.6 & kW per unit & close \\
{}A & DC voltage dip at 0.7 pu & 0.2 & - & 0.207 & kV & close \\
{}A & lowest speed, 0.7 pu for 1 s & 0.705 & - & 0.945 & pu & differs \\
{}A & lowest speed, 0 pu for 0.1 s & 0.9 & - & 0.937 & pu & close \\
{}A & P\_VFD peak after return & 65 & - & 290 & kW per unit & differs \\
{}B, Fig. 75 p. 89 & rectifier current in the dip & 0.0 & not comparable (below the model's 0.17 pu limit) & 0.0 & pu & close \\
{}B & rectifier blocks after & 0.03 & - & 0.012 & s & close \\
{}B & reconnection after return & 0.01 & - & 0.006 & s & close \\
{}B & grid power back to 90 \% & 0.06 & - & 0.3 & s & differs \\
{}C, Fig. 66 p. 79 & grid voltage in the sag & 0.7 & 0.73 & 0.63 & pu & near \\
{}C & change to converter mode & 0.04 & 0.01 & 0.006 & s & close \\
{}C & rectifier current after & 1.75 & - & 0.95 & pu & differs \\
{}C & grid power after / before & 1.11 & 0.04 & 0.81 & - & differs \\
\bottomrule
\end{longtable}}

\begin{center}
\includegraphics[width=0.72\textwidth]{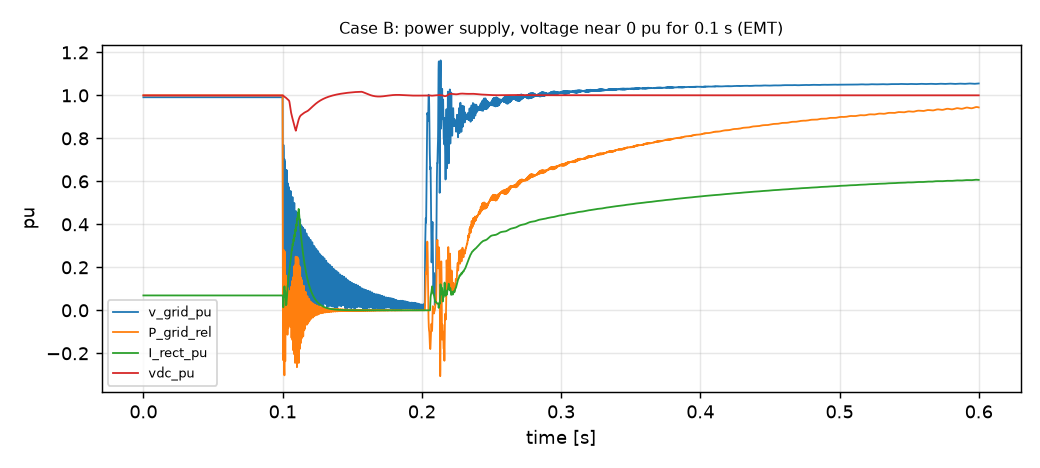}
\par\smallskip{\small Case B on EMT}
\end{center}

\subsubsection*{4.3 Simplifications and what they mean}

The full table is \texttt{tables/\allowbreak{}4\_\allowbreak{}3\_\allowbreak{}simplifications.\allowbreak{}csv} in [DYN]. Those that can change a main conclusion:

{\footnotesize\setlength{\tabcolsep}{3pt}
\begin{longtable}{>{\raggedright\arraybackslash}p{0.104\textwidth}>{\raggedright\arraybackslash}p{0.273\textwidth}>{\raggedright\arraybackslash}p{0.273\textwidth}>{\raggedright\arraybackslash}p{0.273\textwidth}}
\toprule
\textbf{Part} & \textbf{Used instead} & \textbf{Reason} & \textbf{Can change} \\
\midrule
\endhead
{}Network loads & constant impedance & \textbf{the tool's EMT split supports only this} & voltage recovery is easier than with constant power \\
{}Units & no excitation limiters, no stabilizers; no network relays; taps fixed & \textbf{not supported by the tool} & recovery and the collapse boundary: 17 to 28 units start at a reactive limit \\
{}Fault & resistive 0.02 pu at bus 149, balanced & \textbf{tool}: a fault on the campus bus is refused on the EMT split (\texttt{interface\_\allowbreak{}event}); a bolted fault has no phasor solution with the facility & ride-through for a bolted fault at bus 87 is not shown \\
{}Cooling drive on phasor & constant-impedance load & built form is EMT only (time) & campus current after clearing (5 \% of the campus) \\
{}Drive bridge and motor & average bridge, no precharge or current limit; simplified motor & time; document prints no machine data & inrush too large (8.6 times rest current in event 1) \\
{}Event 2 & 285 of 300 MW opens, phasor only & \textbf{tool}: no load switching on phasor, no commanded trip on EMT & frequency peak about 5 \% low \\
{}STATCOM & tool's default regulator & no device data & overshoot after clearing (1.19 pu on EMT) \\
{}Rectifier filters & 2160 / 3600 Hz instead of the document's 360 / 600 Hz & the document's values are unstable at rest in the tool & first cycles after clearing \\
\bottomrule
\end{longtable}}

\subsection*{5 Steady-state assessment}

Without the campus the 2029 case already fails one single outage: line 188-89 gives 0.888 pu at bus 89 (limit 0.90). With 300 MW and no fix the case fails with everything in service: bus 87 is at 0.914 pu, bus 145 at 0.9075 pu (limit 0.95), and 28 of 38 units are at a reactive limit. Of 287 single outages, 51 break a limit and 8 have no power-flow solution: lines 14-121, 14-149, 60-97, 134-60, 149-87, 187-121, 189-187 and unit 46 at bus 189. An unsolved outage is not a pass and not proof of instability; the dynamic study (\S{}9) looked at the worst one. One thermal violation: outage 188-187 loads 187-121 to 101.6 \% of the emergency rating [SS \S{}2].

\textbf{Largest load with no new equipment: 125 MW} (assumption). 130 MW fails marginally at a remote bus (0.8999 pu at bus 129); from 140 MW the outage of 14-149 gives 0.848 pu at bus 42, and from 145 MW it does not solve. 125 MW counts the bus 89 violation as existing; read strictly, the 2029 grid fails before the campus arrives [SS \S{}3; MSG 25, 26].

{\footnotesize\setlength{\tabcolsep}{3pt}
\begin{longtable}{>{\raggedright\arraybackslash}p{0.273\textwidth}>{\raggedright\arraybackslash}p{0.079\textwidth}>{\raggedright\arraybackslash}p{0.062\textwidth}>{\raggedright\arraybackslash}p{0.106\textwidth}>{\raggedright\arraybackslash}p{0.114\textwidth}>{\raggedright\arraybackslash}p{0.264\textwidth}}
\toprule
\textbf{Case} & \textbf{P0} & \textbf{P1 pass} & \textbf{P1 violation} & \textbf{P1 not solved} & \textbf{Lowest voltage, all in service} \\
\midrule
\endhead
{}no campus (r0023) & pass & 286 & 1 & 0 & 0.9835 pu, bus 148 \\
{}300 MW, no fix (r0098) & violation & 228 & 51 & 8 & 0.9075 pu, bus 145 \\
{}300 MW, recommended fix (r0099) & pass & 285 & 2 & 0 & 0.980 pu, bus 148 \\
\bottomrule
\end{longtable}}

\subsection*{6 Voltage stability and system strength}

The limit is voltage stability. With line 14-149 out the nose of the PV curve is at 136.9 MW of campus load (r0105); with all in service at 369.3 MW (r0052). At 300 MW with no fix the 5 \% margin of 4.1.1.3 is \textbf{not met} for P1: eight outages have no solution. With the recommended fix the nose is 36.4 \% beyond the case with all in service and 33.9 \% with 14-149 circuit 1 out; only two outages were traced for the fix, not all P1 [SS \S{}4, \texttt{pv\_\allowbreak{}bus87.\allowbreak{}csv}].

Fault level at bus 87, \textbf{indicative only}: 2028 MVA three-phase (5.09 kA), short-circuit ratio 6.1 for 300 MW, in the project case without the fix. The case has no sequence data; the tool used typical values [SS \S{}5].

\subsection*{7 Corrective actions and alternatives}

Existing before the project: the low voltage at bus 89 after outage 188-89. It needs local reactive support in any case; not designed here.

Caused by the project, fixes at 300 MW [SS \S{}6]:

{\footnotesize\setlength{\tabcolsep}{3pt}
\begin{longtable}{>{\raggedright\arraybackslash}p{0.363\textwidth}>{\raggedright\arraybackslash}p{0.038\textwidth}>{\raggedright\arraybackslash}p{0.083\textwidth}>{\raggedright\arraybackslash}p{0.083\textwidth}>{\raggedright\arraybackslash}p{0.344\textwidth}}
\toprule
\textbf{Fix} & \textbf{P0} & \textbf{P1 violations} & \textbf{P1 not solved} & \textbf{Verdict} \\
\midrule
\endhead
{}A: second circuit 14-149 & pass & 8 & 4 & fail \\
{}B: STATCOM $\pm$200 Mvar at bus 87, no line & pass & 5 & 1 (14-149) & fail \\
{}C: campus at unity power factor, no line & pass & 3 & 4 & fail \\
{}A + B & pass & 5 & 0 & fail: 0.869 pu at bus 200, 187-121 at 101.1 \% \\
{}R2: second circuits 187-121, 14-121, 14-149 + STATCOM 200 & pass & 4 & 0 & fail by 1 \%: 150-149 at 101.2 \%, 149-87 at 100.5 \% \\
{}\textbf{R3: R2 + second circuit 149-87} & pass & 2 & 0 & passes near the campus \\
{}R3 with a smaller or no STATCOM, or unity power factor & pass & 2 to 3 & 1 & fail: loss of the Clinton unit (504 MW) does not solve \\
\bottomrule
\end{longtable}}

\textbf{Recommendation: R3} (recommendation), needed by 2029. The STATCOM gives 39.5 Mvar with all in service and holds bus 87 at 1.000 pu. What it does not solve: bus 89 (0.879 pu after outage 188-89) and bus 129 (0.898 pu after outage 129-128). One trial with 15 Mvar banks there cleared both but caused a high voltage in another outage. The circuit data are copies of the existing lines (assumed): no route, length, cost or build time. The map card on the Run screen shows the campus and the four circuits.

\subsection*{8 Agreement between the studies}

Before the dynamic runs the two tools compared file hash, campus load, total generation, bus voltages and reactive reserve. Final sets: 10 of 10 match for the project case and the fix case (verified) [CHK 4, CHK 5]. Three disagreements, all kept in the exchange:

{\footnotesize\setlength{\tabcolsep}{3pt}
\begin{longtable}{>{\raggedright\arraybackslash}p{0.197\textwidth}>{\raggedright\arraybackslash}p{0.234\textwidth}>{\raggedright\arraybackslash}p{0.216\textwidth}>{\raggedright\arraybackslash}p{0.275\textwidth}}
\toprule
\textbf{What} & \textbf{Steady state} & \textbf{Dynamics lead} & \textbf{Settled how} \\
\midrule
\endhead
{}Line opened in event 1 [MSG 16, 18, 20] & 14-149 (sets the limit; 31.7 \% short of a solution) & 149-87 (carries the campus; 14.7 \% short) & dynamics agreed to 14-149; the 149-87 run stays as an extra case \\
{}Campus load in check sets 2, 3 [MSG 21, 23] & 300 MW & 285 MW & a definition: 285 MW row plus 15 MW row; compared row by row, match; no value changed \\
{}Is the fix a pass? [MSG 25, 26] & recommended & objection: buses 89 and 129 still below 0.90 pu & agreed: not a full pass; verdict YES IF with both named \\
{}Project case, generation & 2565.32 MW & 2565.32 MW & match [CHK 4] \\
{}Fix case, bus 87 & 1.000 pu & 1.000000 pu & match [CHK 5] \\
{}Fix case, reactive reserve & 554.72 Mvar & 554.72 Mvar & match [CHK 5] \\
\bottomrule
\end{longtable}}

\subsection*{9 Dynamic (phasor) study}

\textbf{Event 1, the worst moment:} three-phase fault at bus 149, next to the campus, r 0.02 pu (chosen by the agent), on at 0.1 s, cleared at 0.2 s by opening line 14-149 circuit 1. \textbf{With the fix} (assumption): bus 87 dips to 0.487 pu, the rectifier blocks, the campus supply falls to 6 MW and is back at 285 MW after the ramp; every bus is above 0.90 pu at clearing; bus 87 ends at 0.997 pu and the lowest bus at 0.975 pu, the same as the power flow. 4.1.1.5 is met; the steady-state specialist checked it [MSG 24]. With the 1 s reconnection setting the result is the same, with a higher frequency peak (60.62 Hz). \textbf{Without the fix:} the run stops at 0.91 s with bus 87 at 0.61 pu and voltages falling (\texttt{MAX\_\allowbreak{}ITERATIONS}); read as voltage collapse, not as a run to the end. With the slow reconnection it runs 8 s and ends at 0.881 pu with 28 buses below 0.90 pu. Fail.

\textbf{Event 2, the campus drops} (fix case, 285 of 300 MW, assumption): frequency peaks at 60.556 Hz and settles at 60.22 Hz on governors alone; bus 87 jumps to 1.036 pu and settles at 1.010 pu; all buses end between 0.982 and 1.042 pu; one bus touches 1.064 pu for a moment; no unit or other load is lost. 4.1.1.2 (1)(c) met [MSG 30, 31]. Damping at rest, fix case: lightest mode 7.5 \% at 1.02 Hz [DYN \S{}10].

\begin{center}
\includegraphics[width=0.72\textwidth]{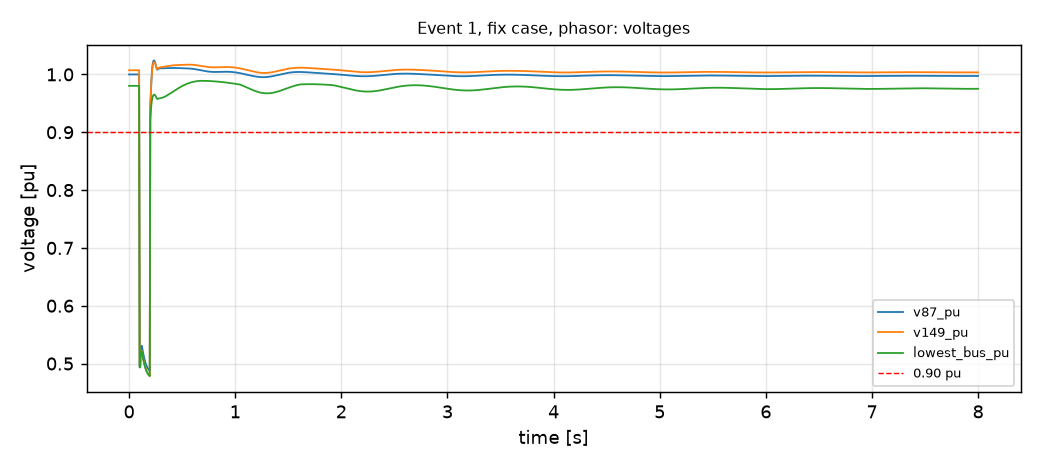}
\par\smallskip{\small Event 1, fix case, phasor voltages}
\end{center}

\begin{center}
\includegraphics[width=0.72\textwidth]{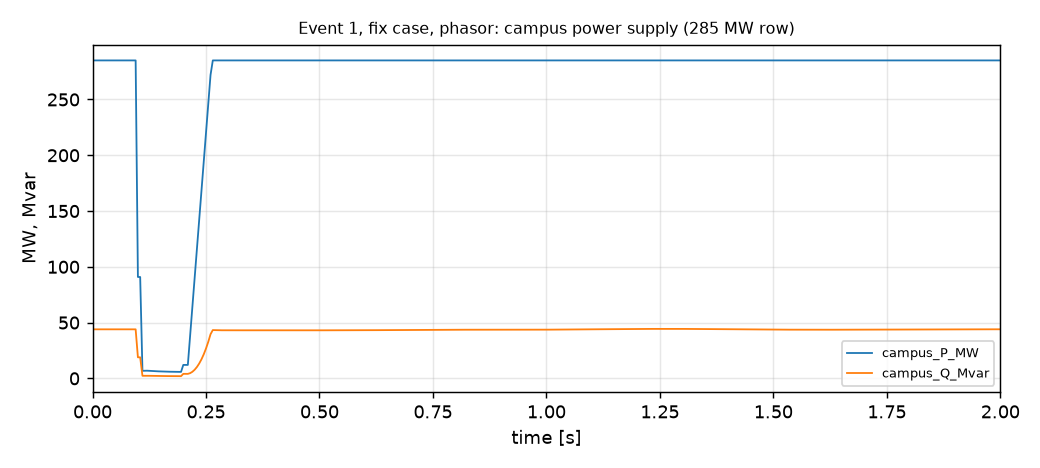}
\par\smallskip{\small Event 1, fix case, campus power}
\end{center}

\begin{center}
\includegraphics[width=0.72\textwidth]{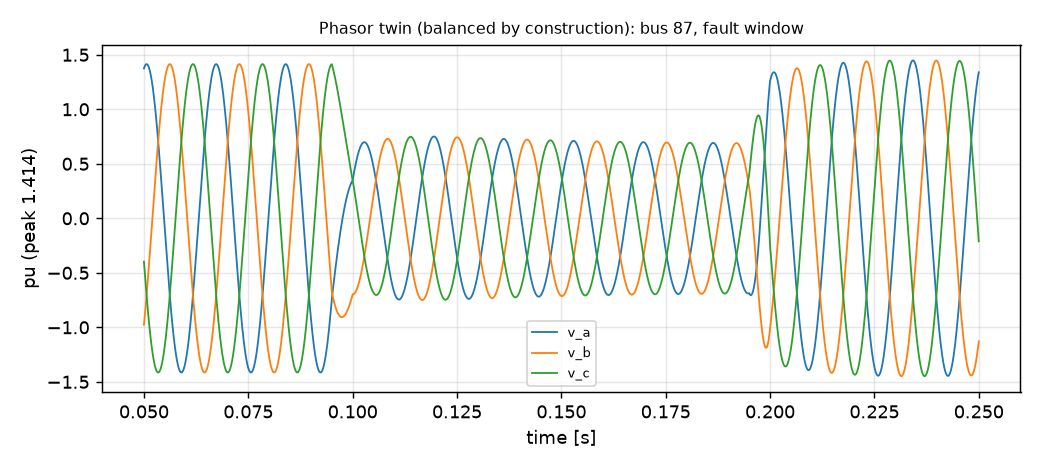}
\par\smallskip{\small Event 1, phasor twin: three phase voltages at bus 87, drawn from magnitude and angle; balanced by construction, the phasor model cannot show anything else}
\end{center}

\begin{center}
\includegraphics[width=0.72\textwidth]{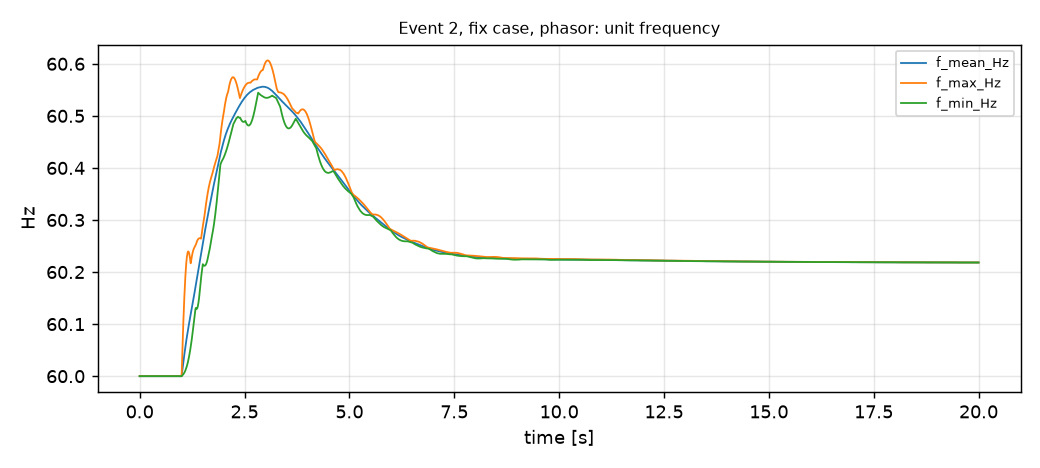}
\par\smallskip{\small Event 2: frequency}
\end{center}

\begin{center}
\includegraphics[width=0.72\textwidth]{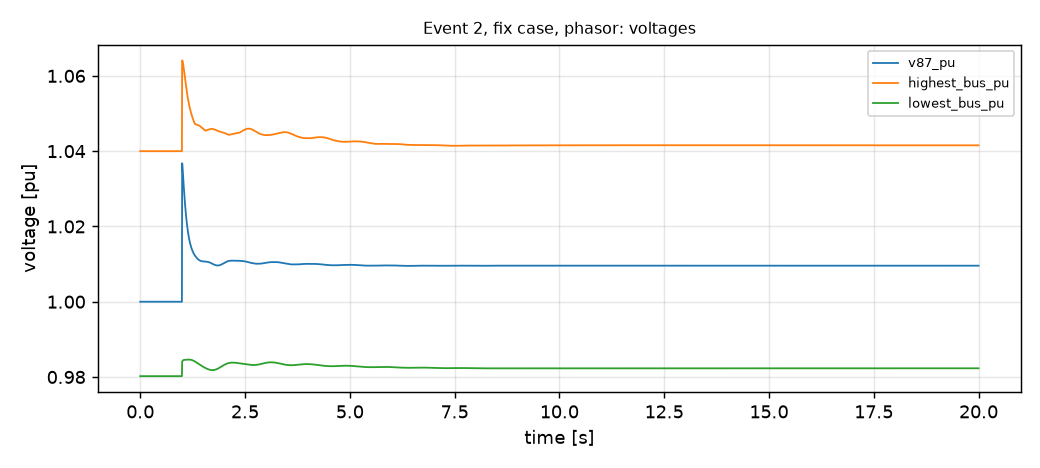}
\par\smallskip{\small Event 2: voltages}
\end{center}

{\footnotesize\setlength{\tabcolsep}{3pt}
\begin{longtable}{>{\raggedright\arraybackslash}p{0.183\textwidth}>{\raggedright\arraybackslash}p{0.099\textwidth}>{\raggedright\arraybackslash}p{0.099\textwidth}>{\raggedright\arraybackslash}p{0.137\textwidth}>{\raggedright\arraybackslash}p{0.251\textwidth}>{\raggedright\arraybackslash}p{0.129\textwidth}}
\toprule
\textbf{Case} & \textbf{Bus 87 lowest} & \textbf{Bus 87 at end} & \textbf{Back above 0.90 pu} & \textbf{Campus supply at end} & \textbf{Run} \\
\midrule
\endhead
{}no fix, r 0.02 pu & 0.390 pu & 0.608 pu & not recovered & 281 MW & stopped at 0.91 s \\
{}no fix, r 0.05 pu & 0.516 pu & 0.611 pu & not recovered & 281 MW & stopped at 0.70 s \\
{}no fix, 1 s reconnection & 0.390 pu & 0.881 pu & not within 8 s & 285 MW & 8 s \\
{}fix, r 0.02 pu & 0.487 pu & 0.997 pu & at clearing & 285 MW & 8 s \\
{}fix, r 0.05 pu & 0.718 pu & 0.997 pu & at clearing & 285 MW (rectifier does not block) & 8 s \\
{}fix, 1 s reconnection & 0.487 pu & 0.997 pu & at clearing & 285 MW & 8 s \\
\bottomrule
\end{longtable}}

Source: \texttt{tables/\allowbreak{}9\_\allowbreak{}event\_\allowbreak{}1\_\allowbreak{}results.\allowbreak{}csv}, \texttt{tables/\allowbreak{}9\_\allowbreak{}event\_\allowbreak{}2\_\allowbreak{}results.\allowbreak{}csv} in [DYN].

\subsection*{10 EMT study}

EMT was needed for the waveforms and for the built cooling drive, which exists only there. Event 1 ran on the full 200-bus network (split solution, 10 $\mu$s), all computed in this run. \textbf{With the fix} (assumption): bus 87 falls to 0.505 pu rms, the fault and the line clear phase by phase at current zeros (1.8 to 7.1 ms after 0.2 s), the voltage is above 0.90 pu 9 ms later and ends at 1.004 pu at 1 s. The campus supply returns at 0.204 s. EMT agrees with phasor on depth, end value and return time. It shows what phasor cannot: a 1 ms collapse to 0.04 pu at fault start, an overshoot to 1.19 pu after clearing while the STATCOM is at its limit (phasor: 1.024 pu), and the drive: DC link to 0.51 pu, speed to 0.952 pu, inrush 8.6 times its rest current (too large, \S{}4.3). \textbf{Without the fix} the two routes fail in different ways and agree that the voltage does not recover: phasor stops at 0.91 s; EMT, run for 5 s, swings slowly (0.61 pu at 1.0 s, 0.90 pu at 2.0 s, 0.69 pu at 3.5 s) and is at 0.818 pu at the end. 4.1.1.5 is not met (assumption; the missing excitation limiters make even this optimistic). The steady-state specialist checked the 1 s fix run (pass) and the first 2 s run without the fix (inconclusive) [MSG 35]; the 5 s run arrived after that check and has no second-agent check. With the fix EMT covers 1 s, not the 5 s of the criterion; the rest is phasor.

\begin{center}
\includegraphics[width=0.72\textwidth]{figures/ev1_fix_emt_v_abc_fault.png}
\par\smallskip{\small EMT: phase voltages at bus 87, fault window}
\end{center}

\begin{center}
\includegraphics[width=0.72\textwidth]{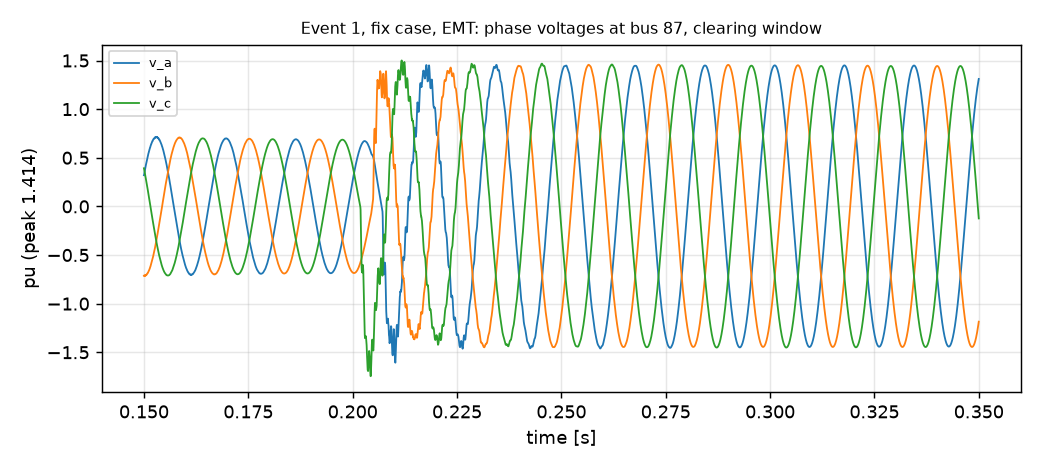}
\par\smallskip{\small EMT: phase voltages at bus 87, clearing window}
\end{center}

\begin{center}
\includegraphics[width=0.72\textwidth]{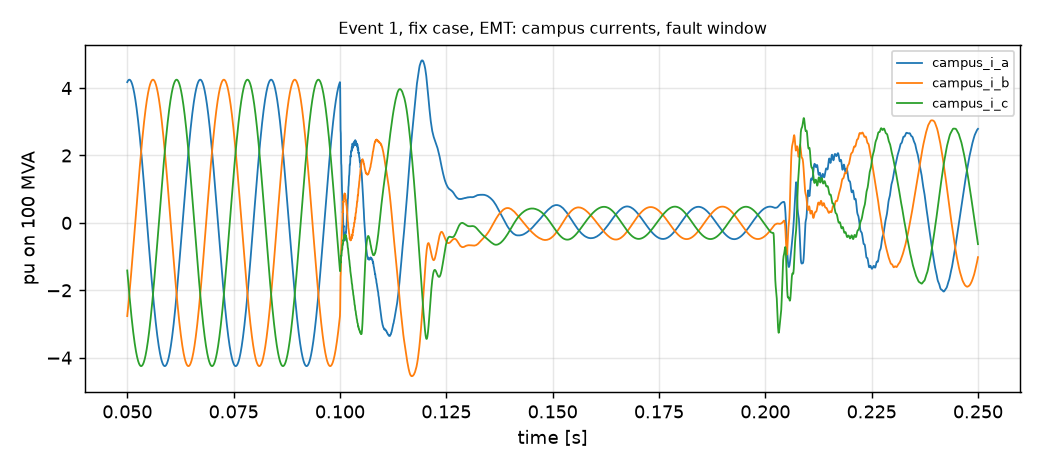}
\par\smallskip{\small EMT: campus currents, fault window}
\end{center}

\begin{center}
\includegraphics[width=0.72\textwidth]{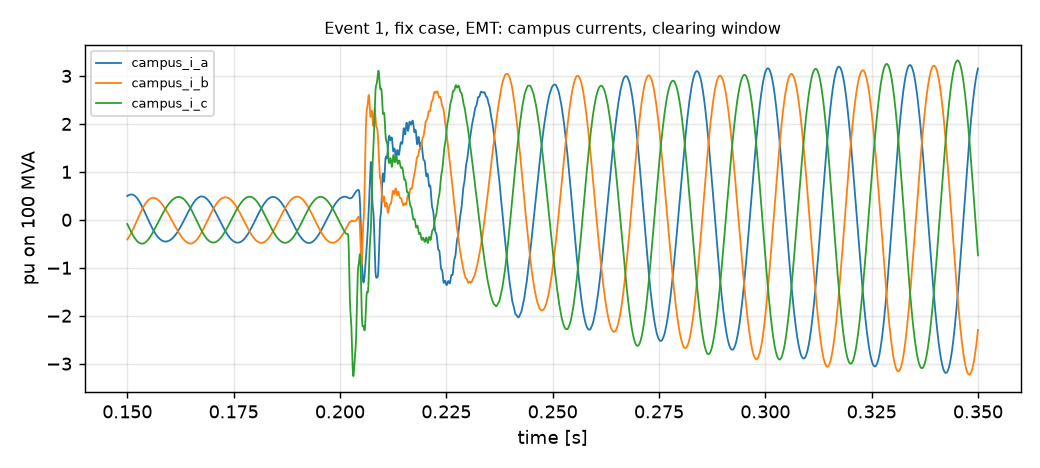}
\par\smallskip{\small EMT: campus currents, clearing window}
\end{center}

\begin{center}
\includegraphics[width=0.72\textwidth]{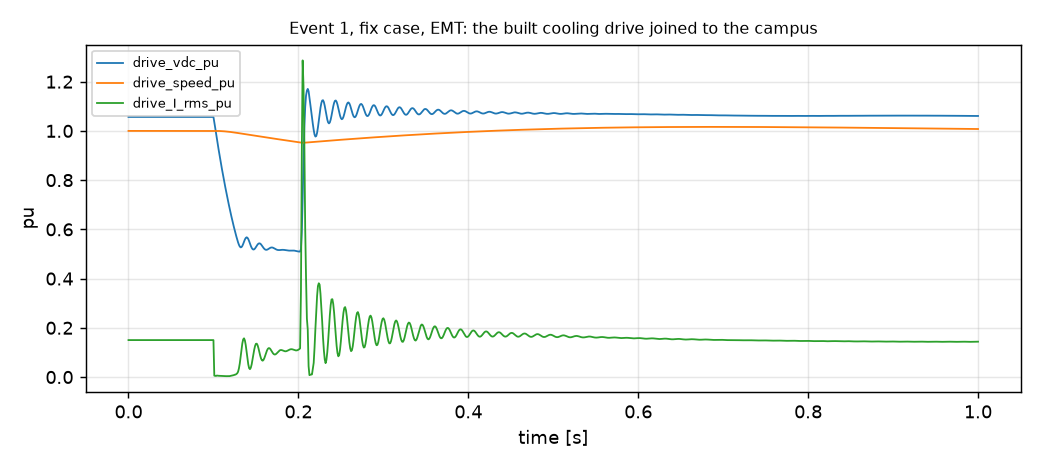}
\par\smallskip{\small EMT: built cooling drive in event 1}
\end{center}

\begin{center}
\includegraphics[width=0.72\textwidth]{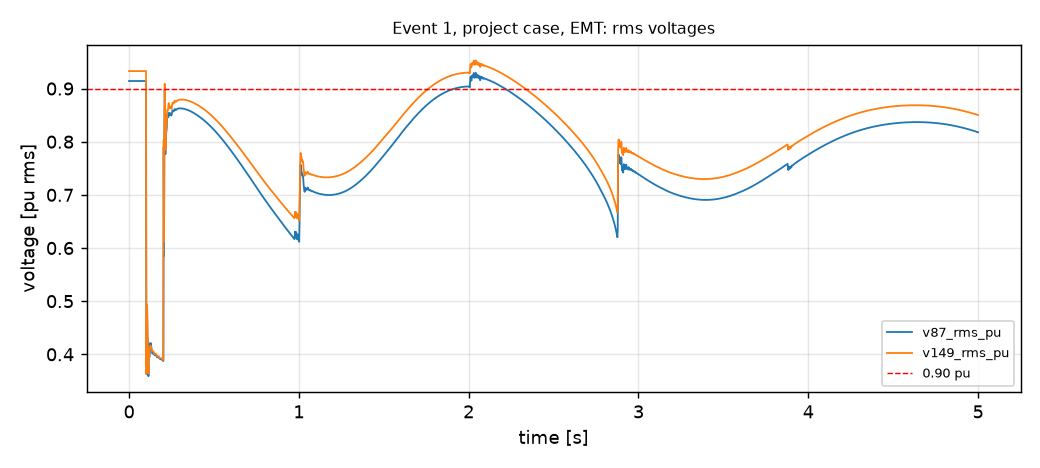}
\par\smallskip{\small EMT, no fix: rms voltage at bus 87}
\end{center}

{\footnotesize\setlength{\tabcolsep}{3pt}
\begin{longtable}{>{\raggedright\arraybackslash}p{0.460\textwidth}>{\raggedright\arraybackslash}p{0.271\textwidth}>{\raggedright\arraybackslash}p{0.203\textwidth}}
\toprule
\textbf{Quantity, event 1, fix case} & \textbf{Phasor} & \textbf{EMT} \\
\midrule
\endhead
{}Bus 87 in the fault & 0.487 pu & 0.505 pu rms \\
{}Bus 87 at the end & 0.9974 pu (8 s) & 1.0036 pu (1 s) \\
{}Back above 0.90 pu & next kept row (5 ms) & 9.3 ms \\
{}Highest voltage after clearing & 1.024 pu & 1.19 pu \\
{}Rectifier blocks after fault start & 10 ms & 20 ms \\
{}Campus supply back & 0.21 s & 0.204 s \\
\bottomrule
\end{longtable}}

Source: [DYN, "Phasor against EMT"].

\subsection*{11 Conclusions and open points}

\begin{enumerate}
\item{} The 300 MW cannot connect in 2029 without new equipment: P0 and 59 single outages fail; the fault at bus 149 ends in collapse on phasor. \textbf{assumption} (load growth chosen by the agent) (\S{}5, \S{}9).
\item{} With no new equipment bus 87 takes about 125 MW. \textbf{assumption} (\S{}5).
\item{} The limit is voltage collapse after the loss of line 14-149. \textbf{assumption} (\S{}5, \S{}6).
\item{} Build second circuits 187-121, 14-121, 14-149, 149-87 and a $\pm$200 Mvar STATCOM. \textbf{recommendation} (\S{}7).
\item{} With the fix the campus rides through the fault at bus 149 and voltage recovers at once, on both routes. \textbf{assumption} (fault impedance, reconnection, constant-impedance loads, no limiters) (\S{}9, \S{}10).
\item{} With the fix the grid survives the loss of the campus. \textbf{assumption} (\S{}9).
\item{} The two tools hold the same operating point. \textbf{verified} (\S{}8).
\item{} Without the fix the voltage does not recover after the fault: phasor stops in collapse, EMT is at 0.82 pu after 5 s. \textbf{assumption}; the 5 s EMT run has no second-agent check (\S{}10).
\item{} Buses 89 and 129 after two remote outages. \textbf{unresolved} (\S{}7).
\end{enumerate}

\textbf{Not expected:} half a fix is worse than none in one place: doubling 14-121 and 14-149 without 187-121 overloads 187-121 with everything in service (102.6 \% of rate A) [SS \S{}6]. And neither 200 Mvar at the site nor unity power factor helps against the loss of one line.

Open, for the owner and the transmission owner: the base year and growth; emergency ratings; line data, routes, cost; STATCOM data; ride-through levels (Nodal Operating Guide); P3, P6, P7; a bolted fault at the campus bus; support at buses 89 and 129.

\subsection*{Appendix A Events studied}

Steady state: P0; 245 branch outages, 38 unit outages, 4 shunt outages; the campus trip [SS \S{}1]. Dynamic: \texttt{tables/\allowbreak{}8\_\allowbreak{}event\_\allowbreak{}1.\allowbreak{}csv}, \texttt{tables/\allowbreak{}8\_\allowbreak{}event\_\allowbreak{}2.\allowbreak{}csv} in [DYN].

{\footnotesize\setlength{\tabcolsep}{3pt}
\begin{longtable}{>{\raggedright\arraybackslash}p{0.150\textwidth}>{\raggedright\arraybackslash}p{0.502\textwidth}>{\raggedright\arraybackslash}p{0.282\textwidth}}
\toprule
\textbf{Value} & \textbf{Event 1} & \textbf{Source} \\
\midrule
\endhead
{}Fault & three-phase, bus 149, r 0.02 pu (second value 0.05 pu) & chosen by the agent \\
{}On / cleared & 0.1 s / 0.2 s (6 cycles) & chosen by the agent \\
{}Cleared by & opening 14-149 circuit 1 & steady state [MSG 13, 20] \\
{}Campus protection & bypass opens below 0.85 pu; rectifier blocks below 0.6 pu & manual p. 76, 80, 88 \\
{}Reconnection & 0 s, 20 pu/s (second run 1 s, 1 pu/s) & chosen by the agent, Fig. 75, 76 \\
{}Event 2 & 285 MW row opens at 1.0 s, no fault, phasor, fix case & request; tool limit \\
\bottomrule
\end{longtable}}

\subsection*{Appendix B Results by event category}

{\footnotesize\setlength{\tabcolsep}{3pt}
\begin{longtable}{>{\raggedright\arraybackslash}p{0.167\textwidth}>{\raggedright\arraybackslash}p{0.167\textwidth}>{\raggedright\arraybackslash}p{0.300\textwidth}>{\raggedright\arraybackslash}p{0.289\textwidth}}
\toprule
\textbf{Category} & \textbf{No campus} & \textbf{300 MW, no fix} & \textbf{300 MW, fix R3} \\
\midrule
\endhead
{}P0 & pass & violation & pass \\
{}P1 (287 events) & 1 violation & 51 violations, 8 not solved & 2 violations, 0 not solved \\
{}P3, P6, P7 & NOT YET STUDIED & NOT YET STUDIED & NOT YET STUDIED \\
\bottomrule
\end{longtable}}

\subsection*{Appendix C Provenance}

\begin{itemize}
\item{} Inputs: \texttt{inputs/\allowbreak{}} (hashes in \texttt{inputs/\allowbreak{}SHA256SUMS.\allowbreak{}txt}); request \texttt{plan/\allowbreak{}request.\allowbreak{}md}; plan \texttt{plan/\allowbreak{}study\_\allowbreak{}plan.\allowbreak{}md}.
\item{} Packets: \texttt{steady\_\allowbreak{}state\_\allowbreak{}results\_\allowbreak{}r1}, \texttt{dynamic\_\allowbreak{}results\_\allowbreak{}r3}, \texttt{handoff\_\allowbreak{}dc2029\_\allowbreak{}r2} (SHA-256 9287e2e5\ldots{}a157e), \texttt{handoff\_\allowbreak{}fix2029\_\allowbreak{}r1} (6529b64a\ldots{}be21), each with \texttt{SHA256SUMS.\allowbreak{}txt}.
\item{} Models and helpers written in this run: the cooling drive \texttt{cooling\_\allowbreak{}drive\_\allowbreak{}dl.\allowbreak{}py} and the helper scripts in \texttt{dynamic\_\allowbreak{}results\_\allowbreak{}r3/\allowbreak{}models\_\allowbreak{}and\_\allowbreak{}helpers/\allowbreak{}}; \texttt{make\_\allowbreak{}results\_\allowbreak{}packet.\allowbreak{}py} in the steady-state packet. No platform file was changed.
\item{} Tools: power\_ss (steady state); powerdae at commit 955795b (phasor, EMT), every run through \texttt{tools/\allowbreak{}run\_\allowbreak{}sim.\allowbreak{}py}.
\item{} Tool refusals met: forecast import of the xlsx block (\texttt{invalid\_\allowbreak{}argument}); STATCOM generator row in the hand-off file; \texttt{interface\_\allowbreak{}event}; \texttt{phasor\_\allowbreak{}form\_\allowbreak{}missing}; \texttt{start\_\allowbreak{}on\_\allowbreak{}limit}; \texttt{MAX\_\allowbreak{}ITERATIONS} stop of the phasor project case.
\item{} Records: \texttt{records/\allowbreak{}events/\allowbreak{}}; checks \texttt{exchange/\allowbreak{}checks/\allowbreak{}0001} to \texttt{0005}.
\end{itemize}

\end{document}